\documentclass[11pt]{article}
\usepackage[T1]{fontenc}
\usepackage[utf8]{inputenc}
\usepackage{amsmath,amssymb,graphicx,booktabs,array,xcolor,microtype,titlesec,caption}
\usepackage[a4paper,margin=2.7cm]{geometry}
\usepackage[numbers,sort&compress]{natbib}

\usepackage{libertine}
\usepackage[libertine]{newtxmath}

\definecolor{accent}{HTML}{17439B}
\usepackage[colorlinks,allcolors=accent]{hyperref}
\hypersetup{pdftitle={A catalogue of over a million periodic orbits of the planar three-body problem},pdfauthor={Milovan \v{S}uvakov}}
\titleformat{\section}{\Large\sffamily\bfseries\color{accent}}{\thesection}{.7em}{}
\titleformat{\subsection}{\large\sffamily\bfseries}{\textcolor{accent}{\thesubsection}}{.7em}{}
\titleformat{\paragraph}[runin]{\normalsize\sffamily\bfseries}{}{0pt}{}
\titlespacing*{\section}{0pt}{2.4ex plus .8ex minus .4ex}{.9ex plus .3ex}
\titlespacing*{\paragraph}{0pt}{1.5ex plus .6ex minus .2ex}{.8em}
\newcolumntype{N}[1]{@{}p{#1}>{\raggedright\arraybackslash}p{\dimexpr\linewidth-#1-2\tabcolsep}@{}}

\newcommand{\Nall}{1\,578\,139}
\newcommand{\Nknown}{231\,667}
\newcommand{\Nnew}{1\,346\,472}
\newcommand{\Nagain}{1\,852}
\newcommand{\Nnewzero}{126\,050}
\newcommand{\Nnewnonzero}{1\,220\,422}
\newcommand{\Nknownnonzero}{802}
\newcommand{\Nroot}{306\,121}
\newcommand{\Nrootnew}{135\,667}
\newcommand{\Nlargeq}{1\,407}
\newcommand{\vr}{\mathbf r}
\newcommand{\vn}{\mathbf n}
\newcommand{\vrho}{\boldsymbol\rho}
\newcommand{\vlam}{\boldsymbol\lambda}
\newcommand{\repo}{\url{https://github.com/suvakov/three-body-catalogue}}
\newcommand{\gallery}{\url{https://suvakov.github.io/three-body-catalogue/}}
\newcommand{\zenodo}{\href{https://doi.org/10.5281/zenodo.25592160}{doi:10.5281/zenodo.25592160}}
\newcommand{\orb}[1]{\mbox{\href{https://suvakov.github.io/three-body-catalogue/\##1}{\texttt{#1}}}}

\newcommand{\orcid}{, ORCID \href{https://orcid.org/0000-0002-5839-9611}{\texttt{0000-0002-5839-9611}}}

\begin{document}
{\noindent\sffamily\bfseries\LARGE A catalogue of over a million periodic orbits\\[2pt]of the planar three-body problem\par}
\vspace{.8em}
{\noindent\large Milovan \v{S}uvakov\footnotemark\hfill{\normalsize\itshape In memory of Veljko Dmitra\v{s}inovi\'c}\par}
\vspace{1pt}
{\noindent\color{black!60}Mayo Clinic, Rochester, MN, USA\par}
\footnotetext{\href{mailto:suvakov.milovan@mayo.edu}{\texttt{suvakov.milovan@mayo.edu}}\orcid}
\vspace{.5em}
{\color{accent}\hrule height .8pt}
\vspace{.8em}
{\small\noindent
Thirteen years ago, Veljko Dmitra\v{s}inovi\'c and I published 13 new periodic solutions of the three-body problem
(Phys.\ Rev.\ Lett.\ \textbf{110}, 114301). The paper encouraged others to search as well, and since then several groups, ours among
them, have found many more. Most of these orbits come from the same two-dimensional search plane that we used in 2013, which is only a
small part of the whole phase space. Over the last decade, different search methods have been
explored both in that plane and far from it. This work focuses on three equal masses moving in a plane without collisions, presenting a
catalogue that combines the \Nknown{} previously known orbits with \Nnew{} new numerical solutions that I found by searches and continuation. Nine in ten of the new orbits have nonzero angular
momentum, and most of the others lie outside the planes searched before. The paper describes only what the catalogue contains and how the orbits were found. The data and an interactive web gallery are at \gallery.
\par}
\vspace{.7em}
{\color{black!35}\hrule height .4pt}
\vspace{-.4em}

\enlargethispage{\baselineskip}
\section{Introduction}

In the eighteenth century, Euler \cite{euler1767} and Lagrange \cite{lagrange1772} found the first periodic solutions of the three-body
problem analytically, with the bodies on a line or at the corners of an equilateral triangle. The general problem has too few conserved quantities to be
solved in this way \cite{bruns1887}, and Poincar\'e saw periodic solutions as the only opening into it \cite{poincare1892}. Later ones were found mostly numerically.

Before 2013, only a few families were known for three equal masses, among them the orbits of Broucke, Boggs, and Davoust
\cite{broucke_boggs1975,broucke1975,davoust1982}, the figure-eight \cite{moore1993,chenciner2000,simo2002}, and the largest set,
Sim\'o's 345 choreographies \cite{simo2001,simo2002}, orbits with nonzero angular momentum in which all bodies follow the same curve.
In 2013, Veljko Dmitra\v{s}inovi\'c and I reported 13 new orbits \cite{sd2013}. We searched a two-parameter plane of initial conditions with zero
angular momentum: in the centre-of-mass frame, one body starts halfway between the other two, which have equal velocities.

Many searches followed \cite{suvakov2014,iasko2014,yasko2015,ss2016,hudomal2015,rose2016,liliao2017,dhss2018,liliao2019,cpc2020}. The
largest lists were computed in Sofia by Hristov, Hristova, and co-workers
\cite{hristov2021,hristov2022a,hristov2022b,hristov2023,hristov2024ff,hristov2024,hristov2024s,hristov2024nc,hristov2025,hristov2026}.
About nine in ten of all known orbits pass through the plane of \cite{sd2013}, and most of the others start from rest. Only
\Nknownnonzero{} of the \Nknown{} known orbits have nonzero angular momentum.
Other searches are outside the present scope. For different masses, Titov found orbits close to the figure-eight
\cite{titov2012}, and Liao and co-workers computed hundreds of thousands of orbits, most of them periodic only up to a rotation
\cite{lijingliao2018,lililiao2021,liliao2020}. Orbits with collisions have been known since Schubart's orbit on a line,
found numerically \cite{schubart1956} and proved to exist later \cite{moeckel2008,venturelli2008}; others followed \cite{broucke1979,iasko2014,yasko2015,rose2016}.

This paper announces a catalogue of \Nall{} periodic orbits, the known ones and \Nnew{} new ones. Of the new orbits, \Nnewnonzero{} have nonzero angular momentum. The other \Nnewzero{} have $L=0$, and about 122\,000 of them pass neither through the plane searched in 2013 nor through a state of rest. The new orbits were
found by several methods, described below. Like most of the known ones, they are
numerical solutions, and their existence is not proved, unlike that of the figure-eight \cite{chenciner2000}.

\begin{figure}[p]
\centering
\includegraphics[width=\linewidth]{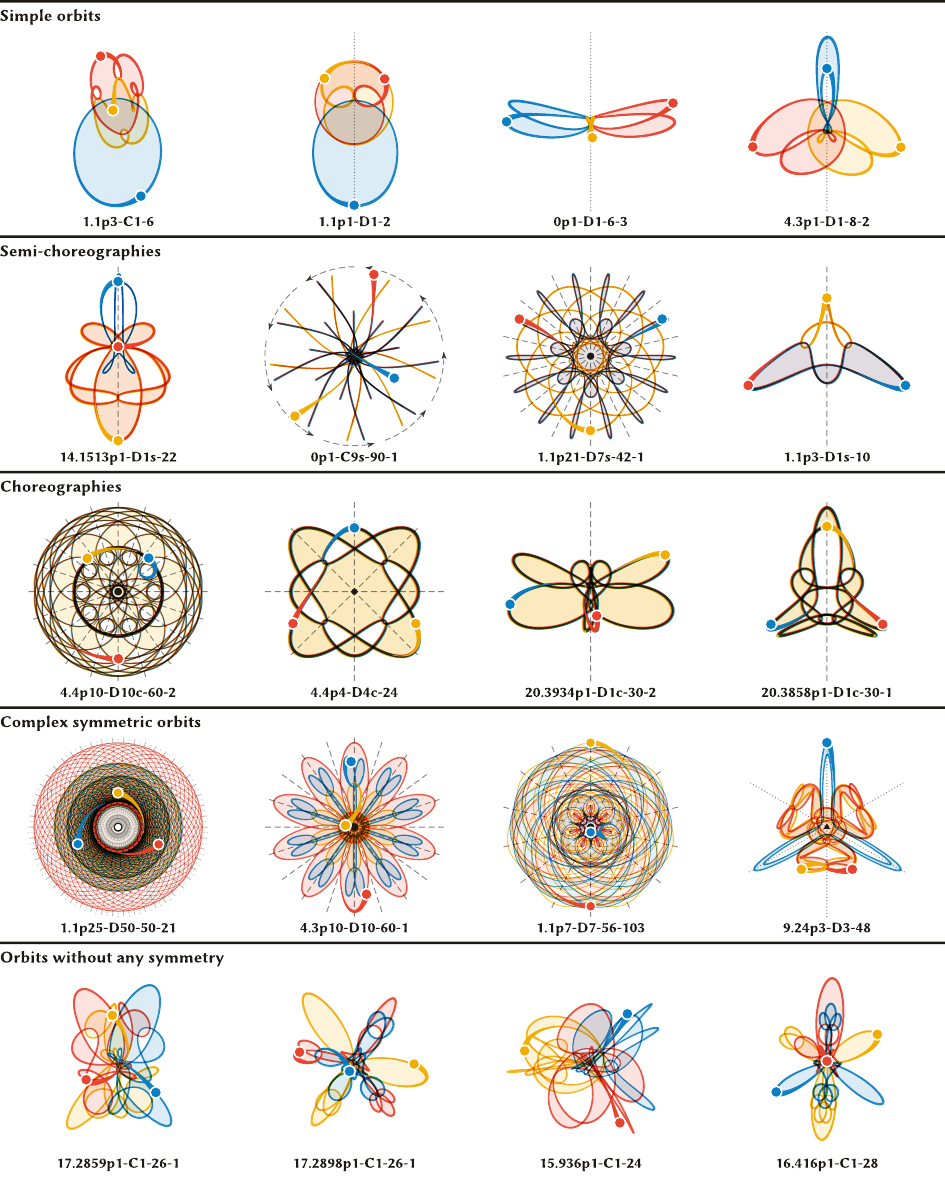}
\caption{\raggedright Twenty of the new orbits, row by row. Simple orbits: \orb{1.1p3-C1-6}, \orb{1.1p1-D1-2}, \orb{0p1-D1-6-3}, \orb{4.3p1-D1-8-2}. Semi-choreographies: \orb{14.1513p1-D1s-22}, \orb{0p1-C9s-90-1}, \orb{1.1p21-D7s-42-1}, \orb{1.1p3-D1s-10}.
Choreographies: \orb{4.4p10-D10c-60-2}, \orb{4.4p4-D4c-24}, \orb{20.3934p1-D1c-30-2}, \orb{20.3858p1-D1c-30-1}. Complex symmetric orbits: \orb{1.1p25-D50-50-21}, \orb{4.3p10-D10-60-1}, \orb{1.1p7-D7-56-103}, \orb{9.24p3-D3-48}. Orbits without any symmetry: \orb{17.2859p1-C1-26-1}, \orb{17.2898p1-C1-26-1}, \orb{15.936p1-C1-24}, \orb{16.416p1-C1-28}. Every body is printed in its own ink, red, blue, or yellow. The inks mix where bodies share a curve, so the choreographies are black.
The dots are the bodies at one instant, with the last part of their paths behind them. Dashed lines are mirror axes that keep every body on its path, dotted ones exchange paths, and arrows show rotations. Scales differ. The names are explained in Section~\ref{sec:data}.}
\label{fig:gallery}
\end{figure}

So many orbits together can give insight into this dynamical system: they can help us understand it better and make it possible to
search for empirical patterns, for example in how the period, topology, and stability of an orbit are related. I hope that the catalogue will be useful in future studies. But there is one more reason to publish it: many of these orbits are also beautiful (Figure~\ref{fig:gallery}). Three equal bodies, with nothing but gravity between them,
draw figures that nobody designed. Such beauty is nothing new in mathematics: abstract objects are often beautiful, though
mostly to those who have learned its language. Here the beauty does not hide. The problem is so simple, and so close to what the eye can follow, that
one need not be a mathematician to see it; it is enough to watch three bodies dance.

Veljko passed away in November 2023, and this catalogue is dedicated to his memory.

\section{Scope of the catalogue}\label{sec:contents}

All orbits are solutions of Newton's equations for three equal masses in a plane ($G=m_1=m_2=m_3=1$, centre of mass at rest). They are
\emph{periodic in the inertial frame}: after one period $T$, all bodies return to their initial positions with their initial velocities.
Orbits that repeat only up to a rotation are not included, and neither are orbits with collisions.

Newton's equations have a scaling symmetry: if all lengths are multiplied by a factor $\alpha$ and the time variable $t$ by $\alpha^{3/2}$, a solution
remains a solution. Its energy is then divided by $\alpha$, and its angular momentum is multiplied by $\alpha^{1/2}$. Every orbit therefore
stands for a whole family of orbits that differ only in scale, and one of them is enough. All orbits in the catalogue are scaled to the energy
$E=-1$. The combinations
\begin{equation}
T^*=T\,|E|^{3/2},\qquad L^*=L\,|E|^{1/2}
\end{equation}
do not change under this scaling, so they can be used to compare orbits given at any energy. At $E=-1$, they are the period and the angular momentum themselves.

\paragraph{Why the number depends on limits.} Consider orbits that are periodic up to a rotation: after one period, the
positions and velocities of all bodies are the same as at the start, but turned by some angle. For a fixed energy, such orbits form curves,
along which $L$ changes. The angle changes along the curve as well, and where it equals $2\pi p/q$ with whole numbers $p$ and $q$, the
orbit closes in the inertial frame after $q$ of these periods. Since there are infinitely many rational numbers $p/q$ in any interval, every such curve
holds infinitely many periodic orbits, and a number of orbits makes sense only together with limits. My searches had three limits:
\begin{itemize}
\item $q\le10$, except in the first searches; \Nlargeq{} new orbits have a larger $q$, up to 30;
\item at $E=-1$, no two bodies come closer than about $0.01$;
\item at most 60 syzygies (instants at which the three bodies are on a line) in one period, and at most 100 in the search for mirror images at $L=0$.
\end{itemize}
The orbits obtained from published ones or from the strong potential (Section~\ref{sec:methods}) do not have the last limit. The known orbits
are listed without any of these limits. The catalogue is not complete. Even within these limits, my searches suggest that
there are many more orbits, because longer searches kept finding new ones.

\paragraph{When two orbits are the same.} Two orbits are counted once if they differ only in scale, starting point, rotation, indices of
the bodies, mirror image, or direction of time. Such orbits have the same topology: the path of the triangle through all possible shapes
goes around the collisions of two bodies in the same way. The topology can be written as a short word (Section~\ref{sec:sphere}). The converse is not true, because many different orbits share one topology, so the orbits
themselves have to be compared. Two orbits are taken as the same if $T^*$ agrees to a relative $10^{-10}$, $L^*$ to $10^{-9}$, and the
positions and velocities agree at all syzygies (Section~\ref{sec:same}). A repeated orbit is not counted as a new one. In 39 cases,
the periods of two orbits agree to a relative $10^{-12}$, but with more digits, all of these orbits are different.

\paragraph{Known orbits.} I collected the known orbits from papers, theses, data sets, and web pages, computed all of them again, and
checked that each one closes after its period. Three published orbits did not close and were left out.
The sources are the numerical works cited in the introduction, except those outside the scope of the catalogue, and
\cite{vanderbei2004,sheen2016,adamini2026,tbo_broucke2026,tbo_bhh2026,shadowhusky2026,hunter2026,kandel2026,pericont2026,pairs2026,reddy2026}.
Most of the known orbits were found in the plane of initial conditions that we searched in 2013 \cite{sd2013}, where one body is halfway between the other two, which have equal velocities. A trajectory that passes through this plane usually
does so twice in one period, at two different points, so the same orbit can be given by two different initial conditions. For this reason, the 421\,562 initial conditions of the largest list \cite{hristov2024s} belong
to 211\,524 different orbits, and each of them is counted once. Every known orbit is listed with its primary reference, the earliest source in which I could find it. My searches found
\Nagain{} known orbits again. ``New'' means that an orbit is in none of these sources. If I have missed a source, please let me know and
I will correct the reference.

\section{How the orbits were found}\label{sec:methods}

The new orbits with $L\neq0$ were found in three steps: find candidates for orbits that are periodic up to a rotation, refine them until they
are solutions, and follow each solution in $L$ to the points where it closes in the inertial frame. With $L=0$, most of the new orbits were
found without the last step. Table~\ref{tab:methods} lists the searches. This section first introduces the notation and the shape sphere, on
which the topology of an orbit is defined, and then describes the steps one by one.

\begin{table}[!htb]
\centering
\begin{tabular}{lr}
\toprule
Search & New orbits \\
\midrule
Joining pieces of two orbits & 504\,581 \\
Choreographies and orbits in which two bodies swap places & 221\,548 \\
Orbits left over from the searches, followed later & 171\,115 \\
Published orbits with $L=0$, followed in $L$ & 144\,623 \\
Mirror images at $L=0$, up to 100 syzygies & 121\,563 \\
Special initial configurations & 87\,370 \\
Orbits of the first searches, followed later & 28\,366 \\
Small and zero angular momentum & 26\,557 \\
Isosceles and collinear symmetric starts & 17\,051 \\
First searches: scans, random starts, mirror images at $L=0$ & 9\,963 \\
Pieces of longer orbits & 9\,604 \\
Orbits of the strong potential, followed to Newton's & 4\,131 \\
\midrule
Total & \Nnew \\
\bottomrule
\end{tabular}
\caption{New orbits by the search that found them first. The searches ran one after another, and many of them started from orbits found by
earlier ones. An orbit that an earlier search had already found is not counted again for a later one, so the numbers do not measure how good the methods are.}
\label{tab:methods}
\end{table}

\subsection{Equations of motion}\label{sec:equations}

Let $\vr_1,\vr_2,\vr_3$ be the positions of the bodies in the plane, and $r_{ij}=|\vr_i-\vr_j|$ their distances. With
$G=m_1=m_2=m_3=1$, the equations of motion are
\begin{equation}
\ddot{\vr}_i=\sum_{j\neq i}\frac{\vr_j-\vr_i}{r_{ij}^{3}},\qquad i=1,2,3 .
\end{equation}
The centre of mass stays at the origin, $\vr_1+\vr_2+\vr_3=0$, so two vectors are enough to describe the three positions. I use the Jacobi
vectors
\begin{equation}
\vrho=\frac{\vr_1-\vr_2}{\sqrt2},\qquad \vlam=\frac{\vr_1+\vr_2-2\vr_3}{\sqrt6}.
\end{equation}
The first one joins bodies 1 and 2, and the second one points from body 3 to the middle between them. The distances are the lengths of
\begin{equation}
\vr_1-\vr_2=\sqrt2\,\vrho,\qquad \vr_1-\vr_3=\sqrt{\tfrac32}\,\vlam+\tfrac1{\sqrt2}\,\vrho,\qquad
\vr_2-\vr_3=\sqrt{\tfrac32}\,\vlam-\tfrac1{\sqrt2}\,\vrho,
\end{equation}
and the equations of motion become
\begin{equation}
\ddot{\vrho}=\frac{\partial}{\partial\vrho}\sum_{i<j}\frac1{r_{ij}},\qquad
\ddot{\vlam}=\frac{\partial}{\partial\vlam}\sum_{i<j}\frac1{r_{ij}}.
\end{equation}
Two quantities are conserved, the energy and the angular momentum,
\begin{equation}
E=\tfrac12\left(\dot{\vrho}^{\,2}+\dot{\vlam}^{\,2}\right)-\sum_{i<j}\frac1{r_{ij}},\qquad
L=\vrho\times\dot{\vrho}+\vlam\times\dot{\vlam},
\end{equation}
where $\mathbf a\times\mathbf b=a_xb_y-a_yb_x$ is a number, the $z$ component of the vector product in three dimensions. The other two components
are zero for vectors in the plane.

\subsection{Shape sphere and topology}\label{sec:sphere}

\paragraph{Counting degrees of freedom.} Three bodies in a plane have $3\cdot2=6$ coordinates and 6 velocities, 12 numbers in all. The
centre of mass takes away two coordinates and two velocities. The remaining 8 are the components of $\vrho$, $\vlam$, $\dot{\vrho}$, and
$\dot{\vlam}$. Two more can be separated: the angle by which the triangle as a whole is turned, because nothing in the equations depends
on it, and the speed of this rotation, because it can be computed from the other numbers when $L$ is given as a parameter. This leaves 6
numbers. Two of them are the size of the triangle and the rate at which it changes. The other four belong to the shape of the triangle: two
coordinates and their two velocities.

\begin{figure}[!htb]
\centering
\includegraphics[width=\linewidth]{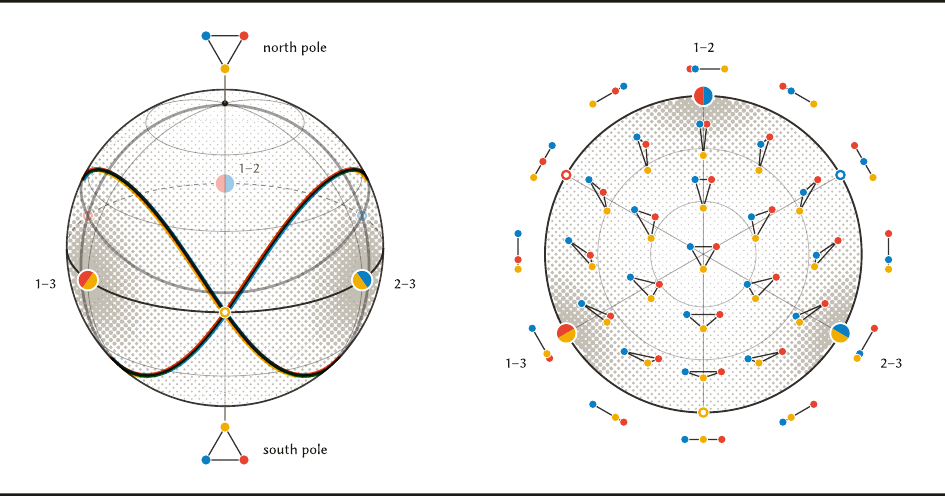}
\caption{The shape sphere. Left: seen from a little above the equator, with the path of the figure-eight in black. Discs of two colours
are the collisions of two bodies, and circles on the equator are the shapes with one body halfway between the others, in the colour of that body.
The surface is darker where $U$ is larger. Right: map of the northern hemisphere, with the triangles drawn at the
points of their shapes, and the order of the bodies on the equator drawn outside the map. Bodies 1, 2, and 3 are red, blue, and yellow. The southern
hemisphere has the mirror images (opposite orientation).}
\label{fig:sphere}
\end{figure}

\paragraph{Size and shape.} These coordinates are best seen after a transformation. The size is measured by the hyperradius $R$, the square root of the moment of inertia,
\begin{equation}
R^2=\vrho^{\,2}+\vlam^{\,2}=\vr_1^{\,2}+\vr_2^{\,2}+\vr_3^{\,2}=\tfrac13\left(r_{12}^2+r_{13}^2+r_{23}^2\right),
\end{equation}
and the shape by the vector
\begin{equation}
\vn=\frac1{R^2}\left(2\,\vrho\cdot\vlam,\;\;\vlam^{\,2}-\vrho^{\,2},\;\;2\,\vrho\times\vlam\right).
\end{equation}
Its length is always 1, so every shape is a point on a sphere, the \emph{shape sphere} (Figure~\ref{fig:sphere}). Triangles that
differ only in size, or are turned by some angle, are the same point. The poles are the equilateral triangles. Going around the triangle, the bodies 1, 2, 3 follow each other
counterclockwise in the northern hemisphere and clockwise in the southern one; this is the \emph{orientation} of the triangle. A mirror image (opposite orientation) changes the sign of $n_z$ and so exchanges the two
hemispheres. On the equator, the three bodies are on a line, so every crossing of the equator is a syzygy. The equator contains the three
collisions of two bodies,
\begin{equation}
\mathbf c_{12}=(0,1,0),\qquad \mathbf c_{13}=\left(-\tfrac{\sqrt3}2,-\tfrac12,0\right),\qquad
\mathbf c_{23}=\left(\tfrac{\sqrt3}2,-\tfrac12,0\right),
\end{equation}
and on each of the three arcs between them, a different body is in the middle. In these coordinates, the distances have a simple form,
\begin{equation}
r_{ij}=R\,\sqrt{1-\vn\cdot\mathbf c_{ij}},
\end{equation}
and so does the energy,
\begin{equation}
E=\tfrac12\dot R^2+\tfrac18R^2\,\dot{\vn}^{\,2}+\frac{L^2}{2R^2}-\frac{U(\vn)}R,\qquad
U(\vn)=\sum_{i<j}\frac1{\sqrt{1-\vn\cdot\mathbf c_{ij}}}.
\end{equation}
The first three terms are the kinetic energy of the change of size, of the change of shape, and of the rotation, and the last one is the potential energy.

A motion draws a path on the sphere. If the orbit is periodic, or periodic up to a rotation, the path is a closed curve. The shortest time
after which the size, the shape, and their velocities repeat is called the \emph{period of the shape} here. The angle by which the triangle
has turned in this time cannot be seen on the sphere, but it follows from the equations of motion. Let $\theta$ be the direction of $\vrho$, the line through
bodies 1 and 2. Because $L$ is conserved,
\begin{equation}
\dot\theta=\frac L{R^2}-\frac{n_x\dot n_z-n_z\dot n_x}{2\,(1-n_y)},
\end{equation}
so the total angle can be integrated from the size and the shape along the path.

\begin{figure}[!htb]
\centering
\includegraphics[width=\linewidth]{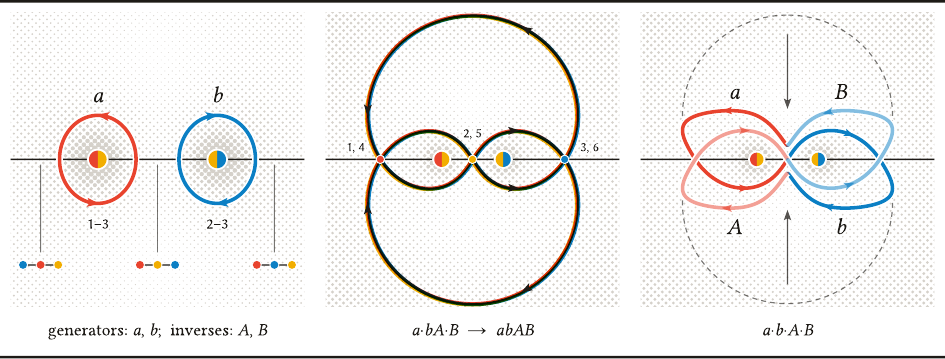}
\caption{Homotopy and words of closed curves. The shape sphere is projected to a plane, with the collision 1--2 at infinity. The line is the equator,
and the two holes are the collisions 1--3 and 2--3. Left: the generators $a$ and $b$, whose inverses are $A=a^{-1}$ and $B=b^{-1}$, and the order of the bodies on each part of the equator.
Middle: the figure-eight. The numbers give the order of the syzygies. Below, every syzygy is written as its letter, or as a dot if body 3 is in the middle.
Right: a homotopy of the same curve, with its top and bottom pulled towards the middle. No hole is crossed, so the topology does not change, and the curve
becomes four turns, one after another: $a$, $b$, $A$, and $B$.}
\label{fig:topology}
\end{figure}

\paragraph{Closed curves and words.} An orbit without collisions never passes through the three points $\mathbf c_{ij}$, so for its curve they are
holes in the sphere. Two curves have the same topology if one can be deformed continuously into the other without crossing a hole. Such a deformation is
called a \emph{homotopy}, and the curves are homotopic. A sphere without three
points is topologically the same as a plane without two: put one of the holes, here $\mathbf c_{12}$, at infinity. A closed curve can then be described by
how it goes around the two holes that are left. Let $a$ be one turn around the first hole and $b$ one turn around the second one, and let $A=a^{-1}$ and $B=b^{-1}$
be their inverses, the same turns in the opposite direction (Figure~\ref{fig:topology}). Every closed curve is a sequence of such turns, that is, a word
made of these four letters. The order of the letters matters, but a letter next to its inverse cancels: $aA$, $Aa$, $bB$, and $Bb$ can be
removed. In mathematics, these words form the free group with the two generators $a$ and $b$. A closed curve has no special starting point, so its word can be read
from any letter: $aab$, $aba$, and $baa$ are the same word, and the last letter can cancel with the first one.

\paragraph{From syzygies to a word.} The word can be read from the syzygies alone. The holes divide the equator into three parts, and each
part has its own body in the middle. When the curve crosses the equator from north to south, write $a$ if body 1 is in the middle and $b$ if
body 2 is. When it crosses from south to north, write $A$ or $B$ instead. If body 3 is in the middle, write nothing. Then remove the letters that
cancel. For example, a curve that goes down where body 1 is in the middle and comes back up where body 3 is has made one turn around the
collision 1--3, and its word is $a$. The figure-eight has six syzygies, with the bodies 1, 3, 2, 1, 3, 2 in the middle, and its word is $abAB$.
Crossings from north to south and from south to north alternate, so the sequence of the bodies in the middle is enough to find the topology,
up to a mirror image (orientation).

\paragraph{One word for each class.} The masses are equal, so the indices of the bodies have no meaning. Other indices exchange the three holes
and change the word: $a$, $b$, and $aB$ are turns around the collisions 1--3, 2--3, and 1--2, and in all three cases, one pair of bodies makes a turn
while the third body stays away from it. The mirror image (opposite orientation) and the opposite direction of time change the word as well, for example $a$ to $A$. All words that are
related in this way form one class: $a$, $b$, $A$, $B$, $aB$, and $bA$ belong to one class, and $ab$, $AB$, $aaB$, and $aBB$ to another one. A class is
represented by its shortest word, and if there are several, by the first of them in the alphabetical order $a,A,b,B$. If a curve can be
contracted to a point, no letters are left, and the word is written as $0$.

\paragraph{Root words and powers.} A word may be a shorter one repeated several times, such as $abABabAB=(abAB)^2$. The shortest word that
gives it in this way is the \emph{root word}, and the number of repetitions is the \emph{power}. An orbit that closes in the inertial frame
after $q$ periods of the shape goes around the same closed curve $q$ times, so its power is a multiple of $q$ (except for the word $0$, whose power is always written as 1). It can also be larger than $q$: a curve
can go around the holes several times in the same way, each time on a different path, before it closes. The orbits of the catalogue have
\Nroot{} different root words, and \Nrootnew{} of these belong only to new orbits. The topology alone does not identify an orbit: the most common root
words are shared by tens of thousands of orbits. But it is useful for finding equal orbits: only orbits with the same root word and power can be the same, so
few of them have to be compared in detail.

\subsection{Methods used to find candidates}\label{sec:candidates}

A candidate is an approximate periodic orbit, given by its states at successive syzygies. A state $x$ consists of $\vrho$, $\vlam$,
$\dot{\vrho}$, and $\dot{\vlam}$ at a syzygy, with the plane turned so that the bodies lie on the $x$ axis. These are six numbers, two for the
positions and four for the velocities, and at given $E$ and $L$, four of them are free. The equations of motion lead from each state to the
next one, $x\mapsto F(x)$. The distance $d$ of two states is the length of their difference at $E=-1$. The searches ran at many fixed
values of $L^*$ between $0$ and $2.6$.

An orbit that has no syzygy at all cannot be found in this way. For $L=0$, this excludes nothing but Lagrange's
solution that ends in a triple collision \cite{montgomery2007}; for $L\neq0$, there are such orbits, for example the rotating equilateral
triangle (Lagrange's known solution).

\begin{description}
\item[Random starts.] The four free numbers of a start are drawn at random, and the solution is followed for up to 60 syzygies. Wherever a
state nearly repeats an earlier one, possibly with the bodies in other places, the part in between is a candidate. The distance $d$ of the two states is its \emph{return proximity}. The six candidates of every
solution with the smallest return proximity are tried. In a variant, the start is first improved by small random steps that reduce the return proximity.

\item[Genetic algorithm.] A population of 300 starts evolves by selection, crossing, and mutation of the four numbers, and the return proximity is
the quantity to be reduced. Starts with a sequence of syzygies that is already common in the population, or already solved, are penalised, so
that the population moves on.

\item[Symmetric starts.] If the bodies are on a line with all velocities perpendicular to it, or form an isosceles triangle with
velocities that fit its symmetry, the motion backwards in time is the mirror image of the motion forwards. If the solution comes to
such a configuration again, the part in between is half of a periodic orbit. Only two numbers have to be searched, and only half of the
period has to be integrated. The first searches also scanned the two numbers of the collinear starts on a grid.

\item[Special configurations.] The same with one number less: starts from an equilateral or a right-angled isosceles triangle, with one
body at rest, with one body halfway between the others, or with a shape that does not change at the first instant.

\item[Joining pieces.] Take two orbits found before, with nearly the same $L^*$, and look for a state of the first one and a state of the second one that are close to each other, $d<1.6$. Follow
the first orbit to its state, continue from the close state of the second one, and change back at the same or at another pair of close states. The result is a longer candidate
with two jumps, one at each change. Short orbits and small jumps are preferred. In 8\,\% of the cases, the second orbit is a piece of a
random solution, which brings in new material. Every orbit that is found can be used again, so this search does not run out of starting
material. It gives many orbits without any symmetry.

\item[Cutting.] The opposite: if an orbit nearly repeats within its period, $d<1.5$, the part in between is a candidate for a shorter one.

\item[Choreographies and swaps.] Random starts and joined pieces in which the bodies must have changed places at the end of the candidate:
every body takes the place of the next one after a third of the period, or two bodies exchange their places after half of the period.

\item[Mirror images at $L=0$.] The same, but the candidate must end in the mirror image of its start, with or without a change of places.
The rotations of the two halves of the period cancel, so the orbit closes in the inertial frame by itself, and nothing has to be followed in
$L$. Earlier searches at $L=0$ mostly used starts from rest or the plane of \cite{sd2013}, where one body is halfway between the other two, which have equal velocities. Both contain only orbits that are also symmetric under a reversal of
time, and because of this symmetry, only two numbers have to be searched. Most orbits of the present kind do not have it, so none of the four free numbers of a
start is known in advance, and the search has to vary all four.

\item[Strong potential.] In the potential $-\sum r_{ij}^{-2}$, called the strong potential, periodic orbits are easier to find. The virial theorem
there takes the form $\mathrm d^2(R^2)/\mathrm dt^2=4E$, so an orbit can be periodic, also up to a rotation, only if $E=0$ and $R$ is constant. With the size fixed by the scaling,
a start at a syzygy then has only two free numbers at a given $L$, instead of four, and only three if $L$ is free as well. The motion is reduced to a path on the shape sphere. For $L=0$ and equal masses, these paths
are geodesics, the straightest lines, of a surface of negative curvature, and it is known that there is exactly one periodic orbit for every topology, apart from
turns around a single collision \cite{montgomery2005}. One can therefore choose any other topology, write down the syzygies that its word prescribes, and easily find
the orbit. Such orbits were then followed while the exponent $\alpha$ in $-\sum r_{ij}^{-\alpha}$ was changed continuously from $2$ to $1$, in
the same way as other orbits are followed in $L$ (Section~\ref{sec:follow}). Where a curve of orbits splits into several branches, the new ones
were followed as well. At $\alpha=1$, the orbits are solutions of Newton's equations.
\end{description}

\subsection{Refining solutions}\label{sec:refine}

\paragraph{From a candidate to an orbit.} Within each part of a candidate, the motion is exact, but the parts do not fit
together. An orbit that is periodic up to a rotation is a chain of states $x_1,\dots,x_n$ without jumps,
\begin{equation}
F(x_j)=x_{j+1}\quad(j=1,\dots,n-1),\qquad F(x_n)=\hat g\,x_1,\label{eq:chain}
\end{equation}
with a fixed scale and a fixed $L^*$. Here the operator $\hat g$ permutes the bodies, for $L=0$ also combined with a mirror image. If it is the
identity, the chain is a whole period of the shape. Otherwise, the chain is only a part of the period, so orbits with such a symmetry are
shorter to compute.

All states are changed at the same time by Newton's method (multiple shooting), which spreads every jump over the whole orbit. Full steps
often fail for a poor candidate, so the length of each step is chosen by an idea of Deuflhard \cite{deuflhard1974}: a step is accepted only
if the correction that would follow it is smaller than the present one, and otherwise a shorter step is tried. The iteration ends when the
jumps are below $10^{-10}$ or, where rounding in a close encounter does not allow this, when the correction is below $10^{-9}$. It is given
up after 25 steps, or earlier if no step is accepted. Many candidates fail. One that converges gives an orbit that is periodic up to a rotation. This orbit may be already known. It may also differ much from
the candidate, because the corrections can be large.

\paragraph{Integration.} The equations of motion are integrated with the Gragg--Bulirsch--Stoer method \cite{gragg1965,bulirsch1966}, in
which results with smaller and smaller steps are extrapolated to step zero. The time variable is changed so that the steps become short when
two bodies are close. The derivatives that Newton's method needs are computed along with the solution by automatic differentiation. The method
has only rational coefficients, so the same program runs in any precision (Table~\ref{tab:precision}).

\begin{table}[!htb]
\centering
\begin{tabular}{llrrl}
\toprule
Step & Arithmetic & Digits & Order & Tolerance \\
\midrule
Search & double & 16 & 14 & $10^{-12}$ \\
Scans on a grid, following in $L$ & double & 16 & 12 & $10^{-10}$ \\
Final refinement & double-double & 31 & 26 & $10^{-25}$ \\
Final refinement, if needed & quad-double \cite{hida2001} & 62 & 30 & $10^{-36}$ \\
\bottomrule
\end{tabular}
\caption{Precision of the integration. The tolerance is the error allowed per step, relative and absolute.}
\label{tab:precision}
\end{table}

\paragraph{Final refinement.} Every orbit that closes in the inertial frame was solved again in double-double arithmetic, and in quad-double
arithmetic where that was not enough. The equations are the same, with the rotation fixed instead of $L^*$. Because all parts of the orbit
are corrected at the same time, errors do not grow over the whole period. The largest jump left in a new orbit is below $3\times10^{-22}$ in
units of the size of the orbit.

\paragraph{Digits for the catalogue.} An unstable orbit returns to its start only if the start is known with many digits. In a last step, the starts of all
orbits, new and known, were therefore computed again with as many digits as each of them needs. The jumps in \eqref{eq:chain} are computed with Taylor series in
multiple-precision arithmetic \cite{mpfr2007}, while double or double-double precision is enough for the derivatives, so that every step of Newton's method gains about ten digits. The
start is written with at least 40 digits, read back, and integrated over the full period. If the orbit does not return to its start within
$10^{-10}$, it gets more digits. In the end, all orbits of the catalogue passed this test.

\paragraph{Stability.} The product of the derivatives of $F$ over one period of the shape shows how a small change of the orbit grows. Two of
its six eigenvalues are 1, because $E$ and $L$ are conserved, and the other four form two pairs $\mu,1/\mu$. An orbit is called linearly
stable if all four lie on the unit circle.

\subsection{Following orbits in \texorpdfstring{$L$}{L}}\label{sec:follow}

An orbit that is periodic up to a rotation belongs to a curve of such orbits. Along the curve, $L^*$ changes, and so does the rotation $\nu$,
the number of turns that the triangle makes in one period of the shape. The curve is followed in small steps: from one solution, a step is made
along the tangent of the curve, and Newton's method brings the new point back to the curve (pseudo-arclength continuation). Turning points in
$L$ are no obstacle, because $L$ is not used as the parameter of the curve. The step is increased when Newton's method converges quickly, and
halved when it fails or when the sequence of syzygies changes.

Whenever the rotation passes a fraction with a small denominator,
\begin{equation}
\nu=\frac pq,\qquad q\le10,
\end{equation}
the equations are solved again with this value of $\nu$ prescribed. (In the first searches, only the number of syzygies in the whole period was
limited, so $q$ could be larger.) The result closes in the inertial frame after $q$ periods of the shape. A
curve is followed in both directions until two bodies come closer than $0.005$ or the triangle becomes 30 times larger (both relative to its
size at $x_1$), a syzygy appears or disappears, the curve returns to its start, or a limit on steps or time is reached. Orbits found by the
searches that lie on a curve already followed are skipped.

About 700\,000 orbits were followed. This is the step that gives the large numbers, and the reason why nine in ten of the new orbits have
$L\neq0$. In some searches, the orbits were also pulled directly to $\nu=0$ or $\pm1$ turns of one pair of bodies, by prescribing $\nu$ and
changing it in steps while $L$ is free.

The same was done with published orbits that have $L=0$, up to 60 syzygies, and no close encounters below $0.0025$ of their size; these curves
were followed down to a distance of $0.0005$ instead of $0.005$. This is the only search that
started from the work of others. Its results are marked in the catalogue.

\subsection{Identifying symmetry}\label{sec:symmetry}

The equations of motion do not change if the plane is turned or mirrored, if the bodies exchange their indices, if the motion starts at another instant, or if time runs
backwards. A symmetry of an orbit is a combination of these operations that turns the orbit into itself. If all bodies keep their indices, the symmetry is purely
geometric, a symmetry of the orbit with labelled bodies. Otherwise, it is a symmetry \emph{with exchange}, which combines a geometric symmetry with a permutation of the bodies: the
turned or mirrored orbit is the same only after the indices are exchanged. The mirror image and the reversal of
time both change the sign of $L$. Therefore, if $L\neq0$, a symmetry with a mirror image must run backwards in time, and one with a rotation must run
forwards.

\paragraph{How symmetries are found.} A symmetry takes syzygies to syzygies, so it is enough to compare the states of the final refinement. The
state at the first syzygy is compared with the state at every syzygy in one period of the shape, for all six permutations of the indices,
with and without a mirror image, and in both directions of time. If two states agree up to a rotation, to a relative $10^{-9}$, the states at all other syzygies are compared in the same way. In exact arithmetic,
one agreement would be enough, because a state determines the motion before and after it, but a very unstable orbit can be close to a symmetric one at one
syzygy and far from it at another. Each agreement gives the angle of a rotation or the direction of a mirror axis. For $q>1$, there
are always rotations: after one period of the shape, the bodies continue on the same paths turned by $2\pi p/q$. In this way, the symmetry is
found from the motion and not from a picture, where an orbit that is only nearly symmetric can look the same.

\paragraph{Nomenclature of symmetry groups.} The rotations and mirror images that turn the picture of an orbit into itself form a group, and it
is named in the usual way. The cyclic group $C_n$ consists of $n$ rotations, by multiples of $360^\circ/n$. The dihedral group $D_n$ consists of the same
$n$ rotations and of $n$ mirror images, so it has $2n$ elements. The group $C_1$ contains only the identity, and $D_1$ only the identity and one mirror image. The catalogue
gives two groups for every orbit. The first one belongs to the orbit with labelled paths: every body has to stay on its own path, which may be shared with another body. The second one also
contains the symmetries with exchange in which the bodies exchange their paths. The orbit \orb{1.1p1-D1-2}, the second one in Figure~\ref{fig:gallery}, has a vertical mirror axis that exchanges the
red and the yellow path, so its groups are $C_1$ and $D_1$. In the choreography \orb{4.4p4-D4c-24}, all bodies share one path, so both groups are $D_4$. The orbit \orb{1.1p3-C1-6}, the first one in the figure, has $C_1$ in both cases.

\paragraph{Choreographies.} If a symmetry changes only the indices of the bodies and the starting instant, without a rotation, a mirror image, or a reversal of time, the bodies follow each
other on the same path. When all three change their indices, the orbit is a choreography, and the delay between two bodies is a third of the period.
When only two do, it is a semi-choreography, and the delay is half of the period.

Table~\ref{tab:symmetry} gives the numbers. Of the \Nnew{} new orbits, 264\,763 have the group $C_1$, all of them with $L\neq0$. Of
these, 53\,087 are choreographies or semi-choreographies, and the other 211\,676, about one in six of the new orbits, have no symmetry of any kind.

\begin{table}[!htb]
\centering
\begin{tabular}{lrr}
\toprule
Symmetry (paths may be exchanged) & New orbits & Known orbits \\
\midrule
No rotation, no mirror axis ($C_1$) & 264\,763 & 12\,182 \\
Rotations only ($C_n$, $n\ge2$) & 731\,252 & 216\,407 \\
Mirror axes ($D_n$) & 350\,457 & 3\,078 \\
\midrule
Total & \Nnew & \Nknown \\
\midrule
Choreographies & 15\,403 & 966 \\
Semi-choreographies & 62\,085 & 80 \\
\bottomrule
\end{tabular}
\caption{Symmetry of the orbits. The choreographies and semi-choreographies are counted in the upper rows too.}
\label{tab:symmetry}
\end{table}

\subsection{Identifying same orbits}\label{sec:same}

The same orbit is found many times: by different searches, from another starting point, with other indices of the bodies, as a mirror image, or
backwards in time. First, every orbit is reduced to its shortest period, so that an orbit passed several times is not counted again, and
scaled to $E=-1$. Two orbits are then compared in two steps.

The first step uses numbers that do not depend on the starting point, the indices, the mirror image, or the direction of time: $q$, the number
of syzygies, $T^*$ to a relative $10^{-10}$, and $|L^*|$ to $10^{-9}$. The word that represents the topology (Section~\ref{sec:sphere}) does
not depend on them either, and it was used in the same way in the search for known orbits.

Different orbits can agree in all these numbers, so the second step compares the orbits themselves, in the same way as an orbit is compared
with itself to find its symmetry. The states at all syzygies of
the first orbit are compared with those of the second one, for every starting syzygy, all six permutations of the indices, the mirror image, and
both directions of time. The two orbits are the same if one of these choices makes all states agree. They then have the same topology as well.

\section{Data and web gallery}\label{sec:data}

The catalogue and the web gallery are at these addresses:
\begin{center}
\begin{tabular}{@{}ll@{}}
Data and programs & \repo \\
Web gallery & \gallery \\
Archive on Zenodo & \zenodo~\cite{zenodo2026}
\end{tabular}
\end{center}
The catalogue is one table with a row for every orbit, new and known. It is given as 16 compressed CSV files, ordered by period, with 100\,000 orbits in each file and the rest in the last one. The data can be used under
the licence CC BY 4.0, and the programs under the MIT licence.

Table~\ref{tab:columns} lists the columns. The units are those of Section~\ref{sec:equations}, with the energy $E=-1$, so the period and the angular
momentum are $T^*$ and $L^*$. Two more tables belong to the catalogue: the references, and the list of all root words.

\begin{table}[!t]
\centering
\small
\begin{tabular}{N{3.7cm}}
\toprule
Column & Content \\
\midrule
\texttt{id} & name of the orbit \\
\texttt{group} & \texttt{new} or \texttt{known} \\
\texttt{reference} & for known orbits, the primary reference, as a number in the table of references \\
\texttt{method} & for new orbits, the search or searches that found it (Table~\ref{tab:methodvalues}) \\
\midrule
\texttt{period} & period $T^*$ \\
\texttt{angular\_momentum} & angular momentum $L^*\ge0$ \\
\texttt{x1}, \texttt{x2} & positions of bodies 1 and 2 on the $x$ axis at the start, which is a syzygy \\
\texttt{vx1}, \texttt{vy1}, \texttt{vx2}, \texttt{vy2} & their velocities; body 3 follows from the centre of mass \\
\texttt{digits} & number of digits with which the start is given \\
\texttt{closing\_error} & largest difference from the start, in any position or velocity, after one period computed from the given digits \\
\midrule
\texttt{shape\_periods} & $q$, the number of periods of the shape in one period \\
\texttt{rotation} & $p$, the number of turns of the line through bodies 1 and 2 in one period, counterclockwise \\
\texttt{syzygies} & number of syzygies in one period \\
\texttt{syzygy\_sequence} & the body in the middle at each syzygy, for one period of the shape \\
\texttt{root\_word}, \texttt{power} & topology (Section~\ref{sec:sphere}), for the full period \\
\midrule
\texttt{symmetry} & symmetry group if the bodies may exchange their paths (Section~\ref{sec:symmetry}) \\
\texttt{symmetry\_bodies} & symmetry group if every body stays on its own path \\
\texttt{display\_angle} & angle in degrees by which the picture is turned to make a mirror axis vertical \\
\texttt{choreography} & \texttt{full}, \texttt{semi}, or \texttt{none} \\
\texttt{free\_fall} & whether all bodies are at rest at one instant \\
\texttt{euler\_start} & whether, at one instant, one body is halfway between the other two, which have equal velocities \\
\midrule
\texttt{stability} & linear stability: \texttt{stable}, \texttt{unstable}, or \texttt{marginal} \\
\texttt{max\_multiplier} & growth of a small error in one period of the shape, the largest $|\mu|$ of Section~\ref{sec:refine}; empty for five known orbits \\
\texttt{closest\_approach} & smallest distance between two bodies \\
\bottomrule
\end{tabular}
\caption{Columns of the catalogue.}
\label{tab:columns}
\end{table}

\paragraph{Names of the orbits.} Every orbit has a name that describes it. For example, \orb{4.4p11-D1c-66} is a choreography with the root word
$abAB$, number 4 among the root words with 4 letters (\texttt{4.4}), and the power 11 (\texttt{p11}). Its symmetry group is $D_1$, the letter \texttt{c}
marks a choreography, and \texttt{s} would mark a semi-choreography. The last number says that it has 66 syzygies in one period. If several orbits
share all of this, they are numbered in the order of their periods, and the number is added at the end, as in \orb{4.4p10-D10c-60-2} from Figure~\ref{fig:gallery}; the first of them has no number, so this is the third one. Names do not change when orbits are added later.

\paragraph{Indices of the bodies.} The masses are equal, so the indices can be chosen freely. In the catalogue, bodies 1 and 2 are the pair that makes the
fewest turns in one period. The choice matters for \texttt{rotation}, because the lines through different pairs can make different numbers of turns. With this choice,
all orbits with $L=0$ have the rotation 0.

\paragraph{Methods.} The column \texttt{method} tells where the first solution came from (Table~\ref{tab:methodvalues}). An orbit that was found in
several ways has several values, unlike in Table~\ref{tab:methods}, which counts every orbit once. Nearly all new orbits with $L\neq0$ were then followed
in $L$ until they closed (Section~\ref{sec:follow}), and this second step is not repeated in the table. For known orbits, the column is empty.

\begin{table}[!htb]
\centering
\small
\begin{tabular}{N{3.1cm}}
\toprule
\texttt{method} & Meaning, with the names of Section~\ref{sec:candidates} \\
\midrule
\texttt{joining} & joining pieces of orbits found before \\
\texttt{cutting} & cutting pieces and lower powers out of longer orbits \\
\texttt{symmetry} & choreographies, swaps, and mirror images at $L=0$ \\
\texttt{special start} & symmetric starts and special configurations \\
\texttt{direct search} & random starts, genetic algorithm, and scans on a grid \\
\texttt{strong potential} & followed from an orbit of the strong potential \\
\texttt{continuation} & followed in $L$ from a published orbit \\
\bottomrule
\end{tabular}
\caption{Values of the column \texttt{method}.}
\label{tab:methodvalues}
\end{table}

\paragraph{Digits and checking.} Many of the orbits are unstable. A small error in the start grows by the factor \texttt{max\_multiplier} in every period of the
shape, so by its $q$-th power in the full period, and sometimes more on the way. The number of digits is therefore different for every orbit (Section~\ref{sec:refine}). It is at least 40, except for two known orbits that keep the 34 digits of
their publication. More than half of the new orbits have 40 digits, nine in ten have 69 or fewer, and the longest start has 401. The largest difference from the start after one
full period, computed from exactly these digits, is given as \texttt{closing\_error}. It is below $10^{-10}$ for every orbit. A program that repeats this check comes with the
data. Whoever checks an orbit has to compute with at least as many digits as the column \texttt{digits} says, or integrate it in several parts. An orbit that does not close
in double precision is not necessarily wrong.

\paragraph{Web gallery.} The gallery runs in the browser and needs no installation. For every orbit, it shows the paths of the three bodies, their motion, the path
on the shape sphere, the mirror axes, and the properties of Table~\ref{tab:columns}, which can also be copied from there. Orbits can be sorted, and they can be selected by most of these
properties, for example only new orbits, choreographies, stable orbits, or one symmetry group, or by a part of the name, such as its root word. Every orbit has its own
address: the address of the gallery followed by \texttt{\#} and the name of the orbit. In this paper, every name of an orbit is a link to it.

\section*{Declarations}

\paragraph{Use of generative AI.} I used Claude (models Opus 5.5 and Opus 5.6, by Anthropic) to write the code used in this work and
to draft the text of this paper. I reviewed and edited the text, and I take full responsibility for the content of the paper and of the catalogue.

\paragraph{Peer review.} This paper has not been peer reviewed, and I do not intend to submit it to a journal. Its main result is the list of orbits, and anyone who
wants to use an orbit can confirm it directly: it is enough to integrate the equations of motion from the given start over one period and to see that the bodies
return. For this reason, I do not see a need for peer review in this case.

\bibliographystyle{unsrtnat}
\bibliography{refs}
\end{document}